\documentclass[prl,twocolumn,amsmath,amssymb,floatfix,letter]{revtex4}
\usepackage[dvips]{graphicx}
\usepackage{color,array,dcolumn}
\usepackage{amsmath}
\usepackage{amssymb}

\begin{document}

\title{Towards frictionless molecular transport in narrow nanotubes}

\author{Alberto Ambrosetti$^1$\footnote[1]{Corresponding author. Email:alberto.ambrosetti@unipd.it}, Pier Luigi Silvestrelli$^1$, Luca Salasnich$^{1,2}$}

\affiliation{
$^1$Dipartimento di Fisica e Astronomia, Universit\`{a} degli Studi di Padova, via Marzolo 8, \textsl{35131}, Padova, Italy\\
via Carrara 1, 50019 Sesto Fiorentino (Firenze), Italy \\
$^2$Istituto Nazionale di Fisica Nucleare, Sezione di Padova, via Marzolo 8, \textsl{35131}, Padova, Italy
}

\keywords{Friction  $|$ Nanotubes  $|$ Transport  $|$ Superfluidity }

\begin{abstract} 
A large fraction of the worldwide energy production is dissipated each year by friction, causing self-evident economical and environmental impact. While search for non-dissipative motion is a long-standing challenge, practical realizations remain essentially limited to low-temperatures, with superconductors (charge transport), or superfluids (mass transport). Here we examine a different quantum mechanism which enables frictionless motion (denoted as {\it superflow}) of small, weakly interacting particles through narrow nanotubes. At T=0 K complete {\it superflow} through ideal carbon nanotubes is possible even in the presence of corrugated interface potentials, below a critical velocity $v_{\rm c}$. This is shown by analysis of the {\it superflowing} density fraction. The critical velocity tends to decrease when energy corrugations become larger, providing a quantum analog of the semi-classical relation between friction and interface energy-landscape. Moreover, partial {\it superflow} (quantum superposition of {\it superflowing} and normal state) can  persist for
velocities exceeding $v_{c\rm}$ by two orders of magnitude, implying quantum-mechanical friction suppression, and gradual transition
to the semi-classical regime.
Viscous effects -possibly emerging at finite temperature are also examined from a kinematic perspective, confirming the possible persistence of ballistic 
transport in the low temperature limit.

\end{abstract}

\maketitle

The relative motion of extended objects in contact is systematically associated
with the rise of finite friction forces and energy dissipation.
At the microscopic level, friction phenomena are most often interpreted in terms
of energy barriers to be overcome during the sliding process. Theoretical modelings largely rely here on
atomistic dynamical simulations~\cite{carkner}, Langevin dynamics~\cite{tosatti},
or first-principle computation of sliding barriers~\cite{cahangirov,righi,silvjcp}. 
While treating electrons via arbitrarily-accurate quantum techniques, all these approaches effectively describe atomic nuclei as
classical particles, governed~\cite{zhong} by Newton's law.
Semi-classical correlations between friction forces and interface energy corrugations are in most cases justified by
empirical observation. However, recent experiments~\cite{majumder,holt,whitby}
evidenced spectacular suppression of friction forces when water flows through narrow carbon nanotubes (CNTs) at room temperature.
As the CNT radii approach the nanometer scale, classical fluid mechanics laws dramatically deviate from experiment
both at the quantitative and qualitative level.
Measured water permeabilities exceed semi-classical predictions~\cite{kannam} by 2-4 orders of magnitude, and exhibit
very steep growth~\cite{secchi} when the CNT radius is reduced, in spite of the higher surface-to-volume ratio. The dramatic failure of both fluid mechanics, and (semi-)classical
molecular dynamics in capturing such effects eventually suggests~\cite{kannam,michaelides,bocquet,michaelides2,jcp,prl,prb,jpcc} that non-trivial quantum mechanisms
should emerge in these systems due to nm-scale confinement.
Surprisingly, no water-flow enhancement was experimentally detected~\cite{secchi} instead in hexagonal boron nitride
nanotubes (HBN-NTs) in contrast with CNTs, although the two systems exhibit nearly-identical geometries.
First-principle calculations 
revealed that the sliding of water on planar HBN is associated with
higher energy corrugations~\cite{tocci,waterslide} with respect to graphene.
Hence, even in the presence of strong quantum effects, friction forces are presumably sensitive to the specific interface potential.

Here we exploit a truly quantum theory for the flow of small particles through very narrow
nanotubes (NTs), accounting for realistic interface potentials $V_{\rm eff}$, computed from first-principle density functional theory (DFT).
The flow of both individual He atoms and H$_2$O molecules is considered.
These particles are not seen here as point-like objects, but are rather associated with wavefunctions.
The change of paradigm is rationalized by the non-negligible De Broglie wavelengths $\lambda_{\rm DB}$.
For instance, a He atom moving at $\sim 200$ m/s acquires a
$\lambda_{\rm DB}$ that already exceeds the NT unit cell length.  Much larger $\lambda_{\rm DB}$ is obtained at lower speeds,
so that the detailed features of $V_{\rm eff}$ cannot be perceived by the particle in a classical sense: corrugations are
{\it averaged} out by the density distribution of the particle.
In the same breath, our model provides a transparent interpretation of dissipative effects, in terms of quantum mechanical
scattering between the flowing particle and the low-lying excitation modes of the NT (i.e. plasmons and phonons).

In our previous works~\cite{prl,prb} we showed that in perfect NTs at $T$=0 K, as long as a critical velocity $v_{\rm c}$ is not exceeded,
particles can flow in the absence of friction ({\it superflow} regime). This is surprisingly true even in the presence of
non-negligible corrugations in $V_{\rm eff}$.   The critical velocity 
is also renormalized by $V_{\rm eff}$: large energy corrugations effectively reduce
$v_{\rm c}$, restricting the {\it superflow} regime to lower speeds.

Here we will further prove that %above $v_{\rm c}$ scattering is admitted and full superflow is ruled out. However, 
partial {\it superflow} (i.e. quantum superposition of
{\it superflowing} and normal states) can persist well above $v_{\rm c}$. This lowers friction forces, and
implies gradual transition from {\it superflow} to the semi-classical regime.
All these effects are missed by (semi-)classical models, and are neither observed in
conventional superfluids.
Finally, we will provide a kinetic description of viscosity, which confirms the viability of ballistic molecular flow at vanishing temperature
in realistic systems, even when phonon scattering is included.

\section{Quantum model for confined flow}

Due to lateral confinement, a particle (an atom or a molecule) flowing through a NT
performs an effective one-dimensional (1D) motion~\cite{prl,jcp} along the NT axis $\hat{x}$.
By interacting with the NT, the particle experiences an effective interface potential
$V_{\rm eff}(x)$, periodically repeated along $x$.
We identify $L$ as the NT unit cell length and $m$ as the mass of the flowing atom/molecule.
We then introduce the following quantum hamiltonian (atomic units are adopted) for a flowing atom/molecule:
\begin{equation}
        H_{\rm eff} = -\frac{1}{2m} \frac{d^2}{dx^2} + V_{\rm eff}(x)\,.
\end{equation}

The effective interface potential $V_{\rm eff}$ is estimated by first-principle DFT,
considering only the translational degree of freedom of a $^4$He atom, and of a single water molecule through different
NTs. More precisely, we examined the (5-5) and (7-7) metallic armchair CNTs, the (8-0), (9-0) and (12,0)
finite-gap zigzag CNTs, and the (5-5), (8,0) and (9,0) HBN-N's.
DFT provides quantum mechanical account for the electronic structure of the whole system.
The semi-local Perdew-Burke-Ernzerhof~\cite{PBE} (PBE) functional is adopted to account for electronic
exchange and correlation terms,
in combination with Grimme's~\cite{d2} D2 van der Waals~\cite{rsscs,proof,exact} (vdW) corrections.
The Quantum Espresso~\cite{qe} suite was exploited for all DFT calculations, introducing a periodic description of the system
based on supercells and ultrasoft pseudopotentials. Electronic wavefunctions are expanded on plane-waves, with an
energy cutoff which
was fixed to 35 Ry and 45 Ry for CNTs and HBN-NTs, respectively. Simulation supercells contain 3 longitudinal replicas of the unit cell for armchair
nanotubes, and 2 replicas for the larger zigzag nanotubes, while a lateral vacuum space of 15 \AA\,
separates the periodic replicas, orthogonally to the NT axis.
Geometric details of the NTs are reported in Table~\ref{tab1}.

\begin{table}[ht]
\centering
\begin{tabular}{ l c c c c}
	\hspace{2.5cm}  & $d$(\AA) \hspace{0.3cm} & \hspace{0.3cm} $L$(\AA) \hspace{0.3cm} & \hspace{0.3cm} $A_2$(meV) \hspace{0.1cm} & \hspace{0.3cm} $v_{\rm c}$(m/s) \hspace{0.1cm}\\
%\\
        \hline
        \hline
\\
	CNT (5,5) - He          & 6.82          & 2.46          & 0.03       & 390.1  \\
	CNT (5,5) - H$_2$O      &               &               & 0.32       & 61.6  \\
	CNT (7,7) - He          & 9.52          & 2.46          & 0.005      & 395.7  \\
	CNT (7,7) - H$_2$O      &               &               & 0.10       & 76.4  \\
	CNT (8,0) - He          & 6.30          & 4.27          & 3.77       & 30.9  \\
	CNT (8,0) - H$_2$O      &               &               & 30.1       & 1.6$ \cdot 10^{-9}$  \\
	CNT (9,0) - He          & 7.08          & 4.27          & 0.76       & 135.2  \\
	CNT (9,0) - H$_2$O      &               &               & 7.85       & 1.0$ \cdot 10^{-3}$  \\
	CNT (12,0) - He         & 9.42          & 4.27          & 0.03       & 219.4  \\
	CNT (12,0) - H$_2$O     &               &               & 0.61       & 11.2  \\
\\
	HBN-NT (5,5) - H$_2$O   & 6.94          & 2.51          & 0.27       & 62.6   87.7  \\
	HBN-NT (8,0) - H$_2$O   & 6.41          & 4.35          & 60.2       & 3.3$ \cdot 10^{-9}$  \\
	HBN-NT (9,0) - H$_2$O   & 7.27          & 4.35          & 15.8       & 1.7$ \cdot 10^{-6}$  \\
\\
\hline
\end{tabular}
        \caption{Diameter ($d$), unit cell length ($L$) and amplitude of the cosinusoidal
	corrugations of $V_{\rm eff}$ ($A_2$) are reported for all NT-particle combinations under exam. The estimated critical velocity $v_{\rm c}$ 
	is given for reference.}
        \label{tab1}
\end{table}

\begin{figure}
{\vskip 1.0cm}
\includegraphics[width=8.8cm]{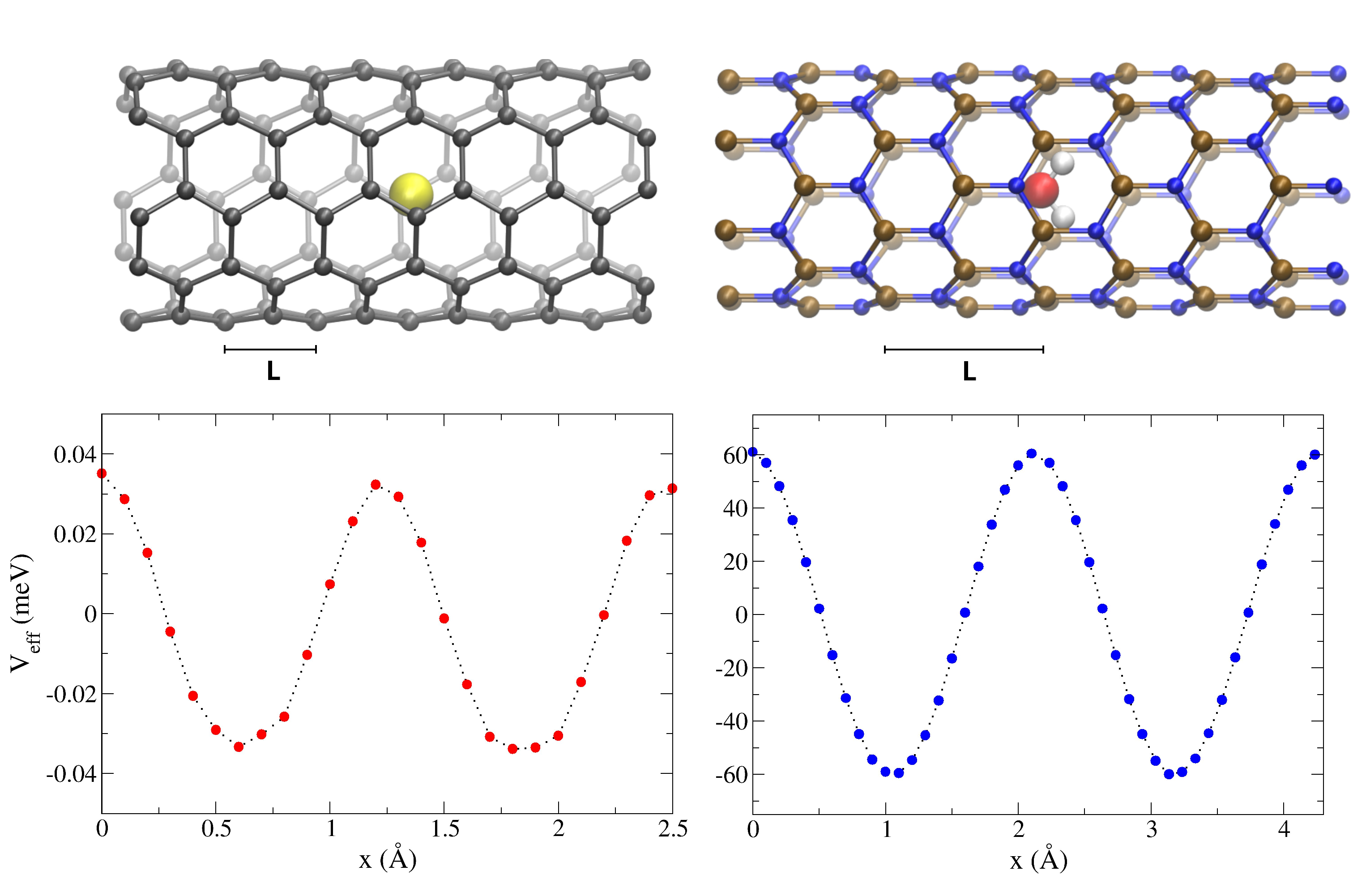}
        \caption{Potential $V_{\rm eff}$ computed as a function of $x$ (particle displacement) computed for {\bf a)} He in the armchair (5,5) CNT, and {\bf b)} H$_2$O in the zigzag (8,0) HBN-NT. The geometries of the two systems are illustrated for reference in the upper panels. The black segments visually indicate the longitudinal size ($L$) of the corresponding CNT unit         cell. A single water molecule tends to align its dipole with the NT axis, due to the anisotropic polarizability of the nanostructure.
        }
\label{fig1}
\end{figure}

By repeatedly sampling the total energy after displacing the internal $^4$He/water
along $\hat{x}$, one extracts the space dependence of the effective potential $V_{\rm eff}$.
At the microscopic level, the corrugation of $V_{\rm eff}$ is associated with the interaction/overlap
between the electronic clouds of the flowing particle and the NT atoms.
In principle, the most general form for $V_{\rm eff}$ is:
\begin{equation}
        V_{\rm eff}(x)=\sum_{n=0}^{\infty}A_n \cos {(K_n x +\phi_n)}\,,
\end{equation}
where $K_n=n2\pi/L$ are the wavevectors compatible with lattice periodicity, $\phi_n$ are
phase shifts, and $n$ is an integer index.
However, as from Fig.~\ref{fig1}, $V_{\rm eff}$ approximately follows a simpler cosinusoidal pattern, associated with
the  single wavevector $K_2=4\pi/L$.
The phase $\phi_2$ can be absorbed by a trivial change of coordinates, and will be neglected hereafter. At the same time,
any constant energy shift produces no physical impact on the flowing particle, so that we set $A_0=0$.
The effective potential is accordingly simplified as $V_{\rm eff}(x)=A_2 \cos {(K_2 x)}$. The key parameters are
the corrugation amplitude $A_2$, and the effective periodicity associated with $V_{\rm eff}$, i.e. $\lambda_2=L/2$.

By diagonalization of $H_{\rm eff}$ one directly determines the single particle wavefunction, and the
corresponding band structure.
Exploiting Bloch's theorem one has
\begin{equation}
        \psi_{q,N}(x)=e^{iqx} \sum_{l} C_{l}^{q,N} e^{i l K_2 x}\,,
        \label{bloch}
\end{equation}
where $q$ belongs to the 1st Brillouin zone (BZ) relative to the periodic potential (i.e.
$-K_2/2<q<K_2/2$),  $N$ is the index of excitation, and $l$ is an integer number.
Schroedinger's equation can be expressed as:
\begin{equation}
        \frac{(l K_2+q)^2}{2m} C_{l}^{q,N}  +
        \frac{A_2}{2} \left( C_{l+1}^{q,N}  + C_{l-1}^{q,N} \right)
        = E_{q,N}  C_{l}^{q,N}\,,
\end{equation}
where $E_{q,N}$ is the energy eigenvalue relative to the state labeled by $q$, $N$.
Numerical diagonalization is straightforward, adopting the parameters reported in
Table~\ref{tab1}.

\begin{figure}
%%%%{\vskip 1.3cm}
\includegraphics[width=7.8cm]{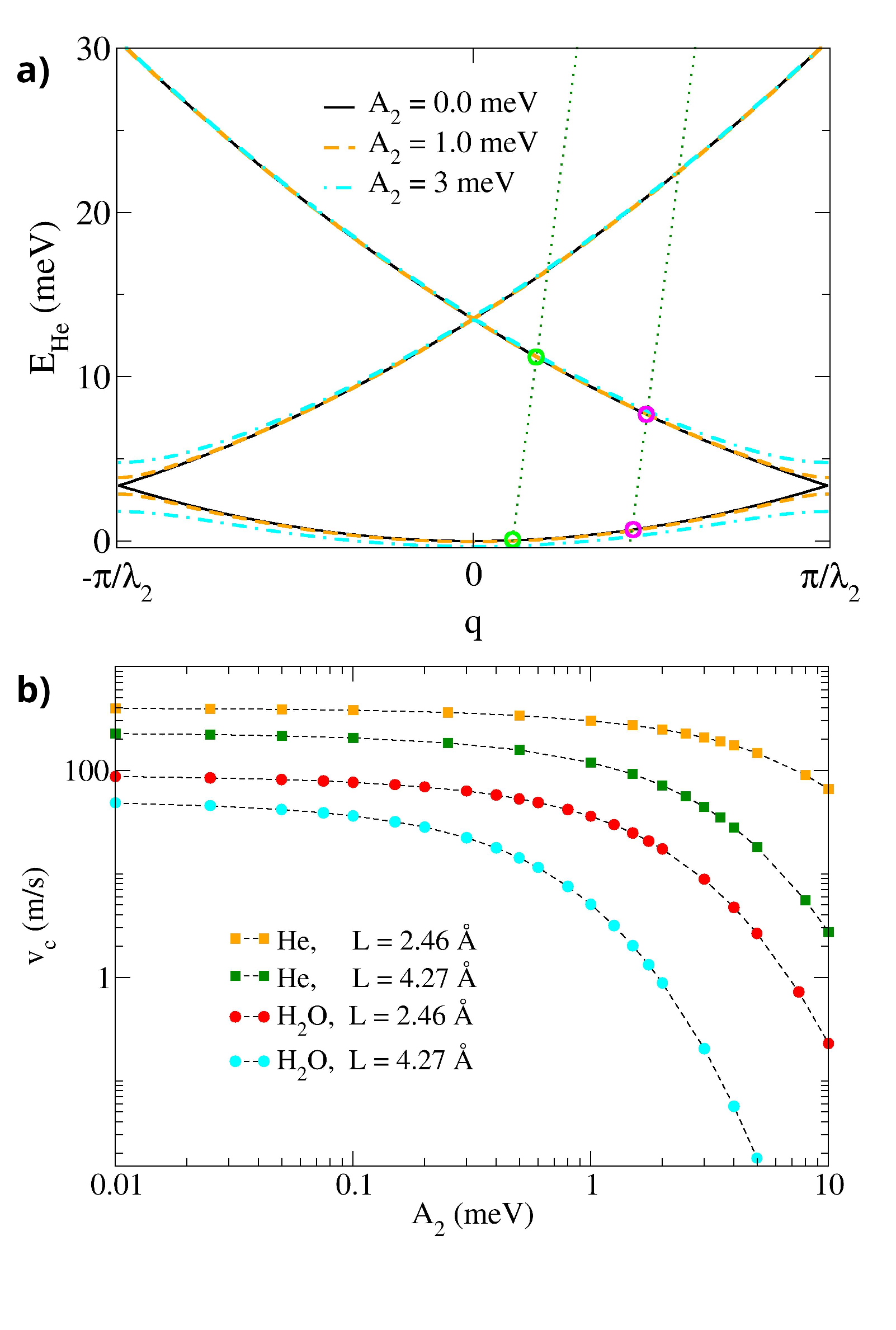}
        \caption{({\bf a)}) Band structure for a single He atom immersed in periodic  potentials due to the interaction with NT walls. Two corrugation amplitudes, namely $A_2$=1.0 meV and $A_2$=3.0 meV, are examined in comparison with free-particle bands ($A_2$=0 meV).   Larger corrugations imply band splitting, and flattening of the ground state band. Dashed black lines in panel indicate the dispersion of the softest (TA) phonon mode. When such lines intersect He bands twice, scattering is admitted, and the system can pass from the upper intersection point to the lower by excitation of a phonon. Pairs of colored circles indicate possible intersections.  The periodicity of the potentials is fixed to $\lambda_2=$1.23 \AA, compatibly with armchair CNTs.  {\bf b)} Critical velocity $v_s$ -- i.e. maximum slope of the ground state band -- for He and H$_2$O immersed in potentials with variable amplitude $A_2$. Two different lattice constants $L$ (compatible with zigzag and armchair CNTs) are considered.
        }
\label{bands}
\end{figure}

In Fig.~\ref{fig1} we visually compare the effective potentials $V_{\rm eff}$ obtained for
He in the (5-5)CNT and  for single water molecule in the (8-0)HBN-NT, whose corrugations amount to $\sim$0.03 meV
and $\sim$60 meV respectively.
As expected, larger corrugation amplitudes $A_2$ imply
stronger deformation of the free-particle parabolic bands (see Fig.~\ref{bands}),
and larger deviation of the wavefunction from a single plane-wave
description. Already at $A_2$=1 meV, the ground state band is visibly split from the first
excited band, and becomes relatively flat.
The neglect of higher-order harmonics does not alter the periodicity of the potential, and the adopted approximation based on a single cosine implies modest deviations (of the order of 2$\%$ in the case of He in the (5,5) CNT). The impact on band structure is essentially negligible.

From Table~\ref{tab1}, we deduce the following trends: {\it i)} finite-gap zigzag CNTs are associated with larger corrugation with respect to metallic armchair
CNTs, due to charge localization; {\it ii)} the corrugation tends to decrease when the CNT diameter $d$ is increased,
due to the smaller overlap between the exponentially decaying electron-density tails of the NT,
and the flowing particle;
{\it iii)} chemically inert He interacts less than  H$_2$O with NT walls; {\it iv)}
when water passes through the more reactive zigzag HBN-NTs, it encounters larger
corrugations than in the corresponding CNTs,
whereas comparable barriers are encountered in the armchair (5,5) NTs. These last results, combined with the
reported~\cite{tocci} free energy corrugations for water on planar HBN (about three times larger
than in planar graphene), suggest
that H$_2$O-NT interactions tend to be amplified by HBN when charge overlap effects are already sizeable. We
recall that while a single water molecule tends to align its dipole moment with the NT axis (see Fig.~\ref{fig1}),
multiple water molecules can explore different configurations,  resulting in larger charge overlap and stronger
coupling at the interface. 
In this case, the discrepancies between the C honeycomb lattice and HBN are expected to be even larger.
We also remark that the realistic flow of multiple water molecules brings a number of complexities~\cite{peeters} such as H-bonds and
dipole orientations, that are beyond the scope of this work. Here we simply considered the translational degrees of freedom of a single water molecule.
The present single-particle approach is not intended to describe fluid water, where hydrogen-bond networks, collective modes, and density fluctuations can contribute to friction forces.
The corrugation of the interface potential arising between water molecule and
(5,5) CNT varies by $\sim 0.04$ meV increasing the cutoff  to 50 Ry. Reducing the simulation supercell from 8 to 2 replicas of the of CNT unit cell the corrugation varies by only $\sim$0.07 meV. Further considering that vdW interactions provide the dominant contribution to energy corrugations, slowly-decaying electrostatic/dipolar-induction interactions can be regarded as reasonably converged.  Adoption of the alternative MBD (many body dispersion) approach for vdW interactions in combination with PBE at
50 Ry cutoff yields comparable corrugation ($\sim 0.27$ meV). 
Modest energy differences were seen in our previous work~\cite{jpcc} including fractional exact exchange.
While numerical uncertainties in DFT total energies -both depending on convergence issues and exchange-correlation functional of choice - can be larger the smallest corrugations reported in Tab.~\ref{tab1}, we consistently observed very
smooth energy variations in our samplings (see Fig.~\ref{fig1}). This finding supports the reliability of our data, and indicates that DFT calculations
can reach surprisingly high sensitivity when addressing the corrugation of potential energy surfaces, i.e. energy variation due to geometrical displacement.

The confinement within the nanotube is effectively harmonic for small displacement, and excitation of {\it transversal} implies an energy cost of 23 meV for He in a (5,5) CNT.
These excitations are neglected here. Their inclusion could slightly renormalize the interface potential. Nanotube defects, such as vacancies or individual adsorbates
on outer NT walls are a possible source of scattering, as readily discussed~\cite{prb} in our previous work. However, modern fabrication techniques enable the
realization of virtually ideal nanotube structures, while full nanotube coverage with adsorbates will eventually restore near-periodicity, and will cause simple
renormalization of the interface potential. Chirality in nanotubes is also evidently relevant, also due to its relation with the electronic bandgap.
In this work two different chiralities (armchair and zigzag) evidenced very different periodicity and width of the interface potential, as a consequence of
the variable electronic structure.

\section{Suppressed scattering and superflow}
Exploiting the computed bands (formally exact once the correct $V_{\rm eff}$ is given), we analyze the quantum
scattering between the flowing particle and the NT.
The particle can transfer part of its energy~\cite{prl,jcp}, to the NT, by
exciting collective quasi-particle modes (i.e. phonons and plasmons).
These collective NT excitations exhibit quasi-linear energy dispersion with respect to
momentum. For instance, the dispersion of the {\it softest} transverse acoustic (TA) CNT phonon can be described~\cite{dresselhaus,zhang}
as $\omega_{\rm TA}(q) \sim v_{\rm TA} q$. In the (5,5) CNT one has
$v_{\rm TA}\sim 4.5\times10^{-3} a.u.$, while other phonon modes and plasmons~\cite{mbdc,jcp} are associated with even higher velocities.
Remarkably, $v_{\rm TA}$ is about $10^4$ times larger than the typical speed of sound in superfluid $^4$He, due
to the much higher stiffness of C-C bonds. 
This implies a surprising resilience of the {\it superflow} with respect to thermal excitations~\cite{prb}.
We restricted here to acoustic phonon modes, considering the nanotube as constrained to be straight. However, low-energy flexural phonon modes 
can take place in nanotubes that are free to bend. We also note that upon nanotube flexion, structural symmetry implies that for any atom that get closer to the flowing particle, there is
another that gets farther by about the same quantity. One reasonably expects this could imply some effective cancellation in the particle-phonon coupling.

If scattering takes place, energy and crystal momentum must be simultaneously conserved.
Conservation of crystal momentum is a consequence of the periodicity of the system: the total
momentum is conserved up to integer multiples of $K_2$, due to Umklapp processes.
We now take a flowing particle having initial crystal momentum $q$, in the $N$-th band.
Its energy will be $E_{q,N}$, while phonon vacuum is initially assumed.
After scattering,  the flowing particle ends up in band $N'$, taking the new crystal momentum $q'$.
Its new energy will be $E_{q',N'}$. Meanwhile, a phonon with crystal momentum $p$ and
energy $\omega_{\rm TA}(p)$ is excited (the TA phonon is taken for reference without loss of generality).
Conservation laws imply that the following equations must be simultaneously satisfied:

\begin{eqnarray}
        \left\{
                \begin{array}{l}
E_{q,N}=E_{q',N'}+\omega_{\rm TA}(p)\,,  \\
q=q'+p+lK_2\,,
                \end{array}
                \right.
\label{system}
\end{eqnarray}
where $l$ is integer.
Graphically (see Fig.~\ref{bands}), energy/crystal momentum conservation
implies that the scattering between the flowing particle and a NT phonon can only take place
in the presence of a double intersection between the particle bands and the (quasi-)linear
phonon dispersion. The upper intersection identifies the starting configuration ($E_{q,N}$), whereas the lower intersection
indicates the final state ($E_{q',N'}$), i.e. after the particle has transferred energy and momentum to the phonon mode.
The double intersection ensures that the same amount of energy and crystal momentum has been transferred from the particle
to the CNT phonon.
Similar relations are found for other phonon bands and plasmons.
Due to the high steepness of the phonon dispersion (determined by $v_{\rm TA}$), transitions are almost {\it vertical},
and the phonon lines can never intersect the single-particle ground state band twice.
Hence, Eq.~\eqref{system} admits no solution if $N=N'=0$.  Double intersection is possible, instead, between a phonon line
and two different bands ($N\ne N'$).
This implies that when the particle occupies a higher-energy band, it can scatter against phonons or plasmons,
ending up into a lower-energy band. Due to energy losses, the particle experiences an effective friction.
Conversely, as long as the particle occupies the ground state band, no scattering
(with energy loss) is quantum mechanically permitted. The {\it superflow} (or frictionless) regime is thus connected with the
occupation of the ground state band.
Since only single-particle flow is addressed here in terms of scattering rates, a direct comparison with water flow experiments is not straightforward, and
this problem is object of ongoing investigations.
When the system is at T=0K, it occupies the phononic and plasmonic ground state. This excludes the possibility of absorption of any number of excitations.
On the other hand, even emission of multiple phonons/plasmons is excluded for the same reason. 
The kinematic constraint (impossibility to conserve energy and crystal momentum together) is the reason why transition are severely restricted. At T=0
one further has no active phonon modes that can be absorbed. Also, occupation of the ground state band for the flowing particle forbids phonon emission with
transition to a lower band.
Internal polarization modes in He could potentially couple to plasmons, but
the excitation energy is relatively high, and the effect is expected to produce a modest contribution. Phonon scattering rates become relevant above the critical velocity and were estimated in
our previous~\cite{prb} work. In the specific case of water, internal and rotational modes could become more relevant, due to their influence on the dipole moment. This could
possibly introduce finite friction below $v_{\rm c}$.
We also note that in finite nanotubes scattering at boundaries remains always potentially viable.

\section{Critical velocity}
Quantum-mechanically, the flowing particle has wave-like character, and should not be confused with a semi-classical point-like object.
In general, the flowing atom/molecule is not moving as a free particle, and its speed is identified with
the group velocity  $v_N(q)=\partial E_{q,N}/\partial q$.
Occupation of the ground state band implies the existence of a critical velocity $v_{\rm c}$ (maximum
velocity threshold),
compatible with frictionless motion,  in analogy with standard superfluidity.
Physically, $v_{\rm c}$ corresponds to the maximum group velocity in the ground
state band $E_{q,0}$, i.e.
\begin{equation}
        v_{\rm c}={\rm Max}_{\{q\in BZ\}} \left(\frac{\partial E_{q,0}}{\partial q}\right)\,.
\end{equation}
When $v<v_{\rm c}$  
the particle can be entirely {\it superflowing}. And even if the same velocity could be encountered in higher energy bands,
the {\it superflowing} solution remains energetically favored.
On the other hand, when $v>v_{\rm c}$ complete {\it superflow} is ruled out due to unavoidable
occupation of excited bands, and scattering is admitted.

Here the Brillouin zone for the flowing atom/molecule depends on the periodicity of the interface potential (which can differ from the nanotube 
lattice constant (in fact it corresponds to $L/2$ in metallic CNTs). Umklapp processes in the particle are a consequence of the BZ. Phonon Umklapp depends in 
principle on the nanotube lattice. However, the Fourier transform of the molecule/phonon interaction is expected to be exponentially suppressed at 
large momenta~\cite{prb} and is accordingly neglected. More prudential $v_{\rm c}$ estimates can be obtained in any case dividing the reported data by a factor 2.

As from Fig.~\ref{bands}, $v_{\rm c}$ is renormalized by $V_{\rm eff}$, and decreases at larger corrugation amplitudes
$A_2$. This concept has no parallel in standard superfluids, and directly stems from the single-particle bands.
In fact, large periodic potentials tend to flatten the ground state band, opening gaps
at intersections.
When $A_2$ is very small, the ground state band is well approximated by a free-particle parabolic
dispersion, which implies $v_{\rm c}\sim K_2/(2m)$.
We note in passing that this specific value of $v_{\rm c}$ is associated with the periodicity of $V_{\rm eff}$,
which oscillates with period $\lambda_2$. More prudentially, the periodicity of the NT
(i.e. the unit cell length $L$) ensures that $v_{\rm c}$ must equal at least~\cite{prl}
$\pi/(L m)$ in the weakly interacting regime.
In the opposite (strong interaction) regime, $v_{\rm c}$ tends to vanish. In fact, large $V_{\rm eff}$
corrugations tend to induce particle localization.
We conclude that the critical velocity in NTs  depends both on the periodicity $\lambda_2$ and
corrugation amplitude $A_2$. At the same time, comparison between H$_2$O and He reveals that
$v_{\rm c}$ increases when the particle mass is smaller, due to the enhanced kinetic energy.

Realistically, we observe that rather large critical velocities (exceeding 1 m/s for water) can
persist when potential corrugations amount to a few meV. This implies that frictionless mass
transport is possible over a relatively broad spectrum of systems.
However, if the particle moves faster than $v_{\rm c}$, occupation of higher-energy bands is
unavoidable, and scattering is permitted.

\section{Partial superflow above the critical velocity}
Quantum mechanical suppression of scattering below the critical velocity introduces evident parallelism
between the {\it superflow} mechanism and superfluidity~\cite{superf1,superf2,superf}.
However, marked differences also emerge between the two phenomena. For instance, while complete {\it superflow}
remains possible in NTs below $v_{\rm c}$ even in the presence
of corrugated $V_{\rm eff}$, the same is allegedly not true in superfluids:
in fact, periodic potentials directly reduce~\cite{leggett,saam,pethick} the superfluid density fraction,
inducing finite friction forces. Renormalization of $v_{\rm c}$ associated with
{\it superflow} is a single-particle band effect which is not straightforwardly transferable to superfluids.
Finally, a conventional superfluid can act both as a medium and as a flowing object, whereas
net distinction is witnessed in {\it superflow} between the NT and the flowing atom/molecule.

The next question is whether {\it superflow} can also occur
in partial form (i.e. in combination with the normal state) when $v_{\rm c}$ is exceeded.
In the hypothesis of partial {\it superflow}, the average 1D  density $\bar{\rho}$ of the flowing atom/molecule
should be separable into a
{\it superflowing} ($\rho_s$) and an {\it interacting} ($\rho_n$) component, such that, $\bar{\rho}=\rho_s+\rho_n$.
Clearly, the single-particle picture adopted here differs from the many-body formalism of conventional superfluids,
so that the {\it superflowing} component should not be confused with the superfluid fraction.

To describe the {\it superflowing} component, we build a variational wavefunction for the particle, superposing
states from the four lowest bands, with equal crystal momentum $q$ (in the BZ). Generalization to a higher number of
bands is straightforward, while the adopted four-band approach produces negligible numerical changes with respect to a three-band approximation. 
The largest part of the weight is concentrated on the two lowest states at low $A_2$. Moreover, the fourth band has much 
higher energy. Restriction to three states is thus regarded as sufficient.
Here
\begin{equation}
        \phi_{q,\rm T}=a_0 \psi_{q,0} + a_1 \psi_{q,1} + a_2 \psi_{q,2}+ a_3 \psi_{q,3}\,.
\end{equation}
Normalization is enforced by the relation $|a_0|^2+|a_1|^2+|a_2|^2+|a_3|^2=1$. The group velocity of each band
at BZ momentum $q$ is defined by $v_i(q)=\partial E_{q,i}/\partial q$. Hence, the overall group velocity
associated with $\phi_{q,\rm T}$ becomes
\begin{equation}
v_{\rm av}=|a_0|^2 v_0(q)+|a_1|^2v_1(q)+|a_2|^2 v_2(q)+|a_3|^2 v_3(q).
\end{equation}
In fact, the average velocity can be defined as $v_{\rm av}=lim_{\delta k \rightarrow 0} \left(\langle \phi_{\rm q+\delta k,T} | H | \phi_{\rm q+\delta k,T}\rangle - \langle \phi_{\rm q,T} | H | \phi_{\rm q,T} \rangle \right) / \delta k$.
Recalling that the wavefunctions of choice are eigenstates of crystal momentum, off-diagonal terms disappear.
In fact, the energy eigenstates $\psi_{q,n}$, with crystal-momentum $q$ and band index $n$ are mutually orthogonal.
The variational state of choice has a well defined momentum, and the average velocity is fixed. However, it
represents a wavepacket, combining different energy eigenstates, which evolve with different phases in time.
The time evolution of a wavepacket of type $\sum_n a_n \psi_{q,n}$ is given by $\sum_n e^{-iE_{q,n}t} a_n \psi_{q,n}$. Since the factors $a_n$ only acquire
an imaginary phase upon evolution, their relative weight remains unchanged, unless scattering occurs.
Once a (reasonable) average group velocity is fixed, it is possible to determine the parameters
$|a_i|$ (and $q$) that minimize the total energy $E_{\rm tot}(q)=\sum_i |a_i|^2 E_{q,i}$,  compatibly with the selected $v_{\rm av}$.
Non-vanishing $|a_0|$  indicates persistence of a {\it superflowing} density fraction
$\rho_{\rm s}/\bar{\rho}=|a_0|^2$.
The superflowing density fraction should not be confused with the concept of superfluid density, and should not be viewed as a physical density of a fluid. It simply represents the fractional probability for the particle to occupy the ground state, where scattering
is suppressed, in the single-particle limit.
Dealing with a single particle, the meaning of the {\it superflowing} density fraction $\rho_{\rm s}$  is
best understood in terms of scattering probability. During time evolution, the trial wave function can be
formally separated into its components. Hence the system has probability $|a_0|^2$ to be found in the
{\it superflowing} state, where scattering is quantum mechanically forbidden. At the same time,
the particle has probability $|a_i|^2$ to occupy the $i$-th excited state, which is associated with finite
scattering rate and non-vanishing friction (normal state).
When many particles flow through the NT at sufficiently low density to avoid particle-particle interactions,
one expects that the average friction will be eventually suppressed proportionally to $\rho_{\rm s}/\bar{\rho}$.

\begin{figure}
%%%%{\vskip 1.3cm}
\includegraphics[width=8.5cm]{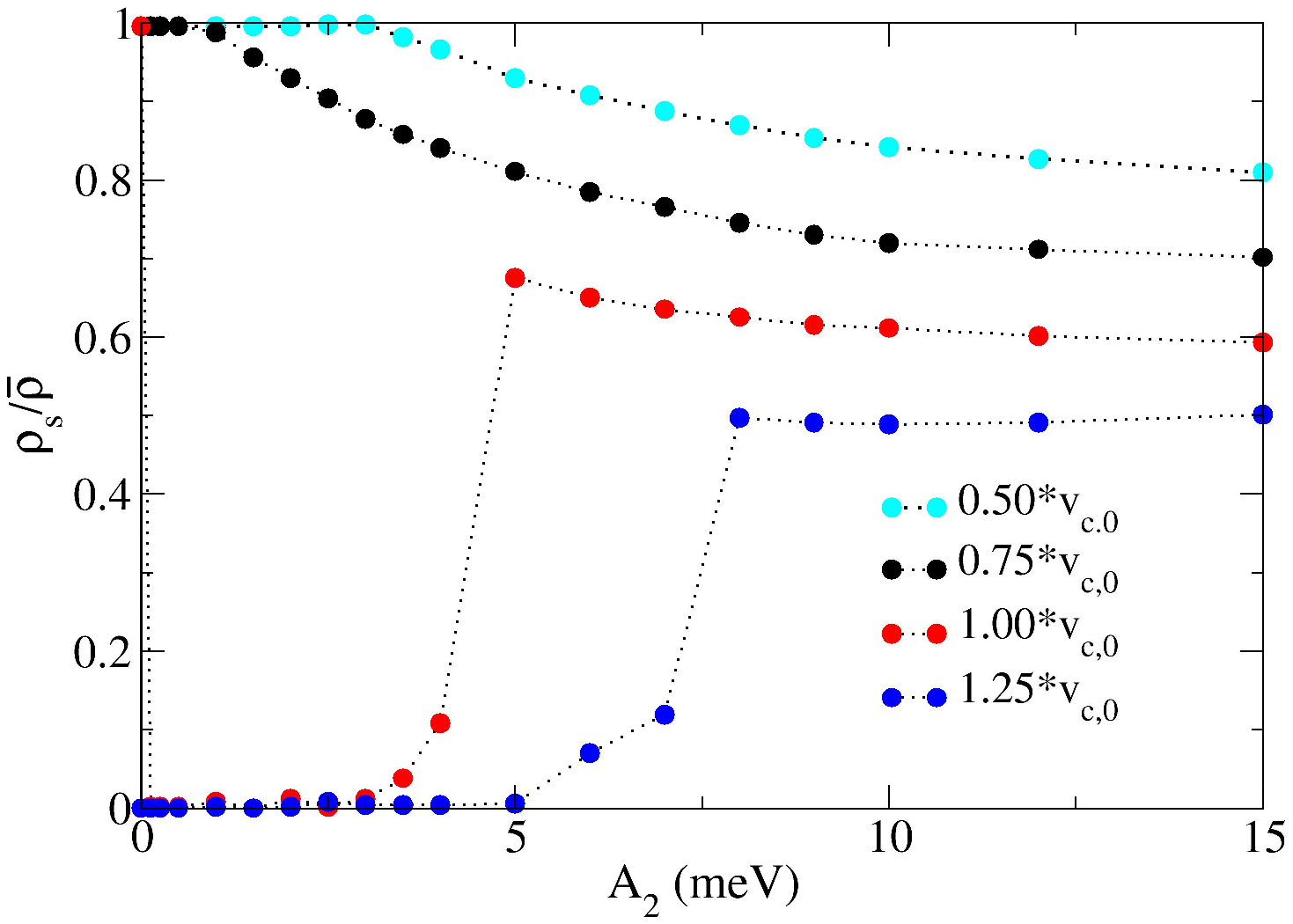}
	\caption{{\it Superflowing} fraction $\rho_s/\bar{\rho}$, for He, as a function of the corrugation amplitude $A_2$. The periodicity of the potential is fixed compatibly with the (5,5) CNT. Four different values of the average group velocity $v_{\rm av}$ are explored,         namely the critical velocity at vanishing $A_2$ ($v_{\rm c,0}$), and fractional values.
       }
\label{fraction}
\end{figure}

As from Fig.~\ref{fraction}, $|a_0|$ remains indeed finite even when the group velocity exceeds $v_{\rm c}$.
For instance, when $A_2=8$ meV for He in an armchair CNT, the actual $v_{\rm c}$ is about 4 times smaller than the
free particle value ($v_{\rm c, 0}$ --
obtained at $A_2=$0 meV). This could naively lead to the erroneous conclusion that {\it superflow} should undergo
strong suppression due to energy corrugation.
However, by setting $v_{\rm av}=v_{\rm c, 0}$ in the very same potential, one obtains $\rho_s/\bar{\rho} \sim 0.6$.
The {\it superflow} is largely persisting, although $v_{\rm av}$ largely exceeds $v_{\rm c}$. Only at larger $A_2$
one observes sizeable reduction in the {\it superflowing} density fraction.
This indicates a gradual transition between the {\it superflowing} and the normal state.
A second, interesting feature is the non monotonic behavior of $\rho_{\rm s}/\bar{\rho}$ found at $v_{\rm av} \ge v_{\rm c, 0}$:
at moderate $A_2$ one observes a rapid jump in the {\it superflowing} density fraction, followed by a gradual decrease.
The rapid variations of $\rho_0$ in Fig.~\ref{fraction}, are related to a shift in band occupation at
supercritical velocities. There, the system passes from belonging almost entirely to the second band, to occupying a mixture of states in bands
one and three. Higher bands are associated to much higher energy, and their occupation is expected to be suppressed.
A superposition of faster and slower states becomes energetically more convenient for the system, which is constrained to respect the velocity of reference $v_{\rm av}$.
Since the slower states belong to the ground state band, the superposition eventually introduces a finite {\it superflowing} density fraction.

The terminology {\it superflow} indicates here the virtually frictionless transport of individual atoms/molecules, in ideal nanotubes (without defects), at T=0. When these
constraints are not met, scattering becomes viable. However, scattering events remain rare and ballistic flow is still possible, as noted in our previous~\cite{prb}
work

\subsection{Viscous force}
Here we calculate the viscous force experienced
by a He atom moving through a medium, focusing on the role of phonon modes.
Finite temperatures involve thermal occupation of phonon/plasmon modes in the nanotube, which introduces the possibility of scattering events even
below the critical velocity. Our previous work~\cite{prb} demonstrated that He flow is associated with very large mean free paths, compatible          
with ballistic transport even at room temperature. Here we complete the picture addressing the problem from an alternative point of view, and 
confirming the viability of ballistic transport.
We consider two physically distinct cases: a quantum fluid and a crystalline
solid (the carbon nanotube). In both cases we show, using standard kinetic
theory arguments, that the phonon viscosity $\eta$ vanishes as $T\to 0$
due to finite-size effects, namely the saturation of the phonon mean free
path at the system size $L_{\rm s}$ (ballistic regime).

We also discuss the phonon thermal conductivity $\kappa$, which has the
same kinetic structure as $\eta$, and its behavior in the ballistic regime.
Finally, we consider the ratio of viscosity to entropy density $\eta/s$,
which in the ballistic regime vanishes as $T\to 0$.

\subsection{Phonon viscosity in fluids}

At low temperature, the viscosity of a quantum fluid is dominated by phonons
\cite{kala,zadoro,tolos}. The phonon contribution reads
\begin{equation}
\eta = {1\over 5} \, c_{\rm ph} \, \rho_{\rm ph} \, l_{\rm ph}\; ,
\end{equation}
where $c_{\rm ph}$ is the phonon velocity, $\rho_{\rm ph}$ the thermal phonon contribution to the mass density,
and $l_{\rm ph}$ the mean free path.

The relaxation time can be written as
\begin{equation}
\tau_{\rm ph} = {1\over \displaystyle{1\over \tau_{\rm 3ph}} +
{\displaystyle 1\over \tau_{\rm FS}} } \; ,
\end{equation}
where $\tau_{\rm 3ph}$ is due to three-phonon processes and
$\tau_{\rm FS}=L_{\rm s}/c_{\rm ph}$ is the finite-size cutoff.

Two-phonon processes do not contribute to relaxation because of the
kinematic constraints imposed by the linear phonon dispersion, so that
three-phonon processes provide the leading dissipative mechanism.

At low temperature $\tau_{\rm 3ph}\to \infty$, hence $\tau_{\rm ph}\to\tau_{\rm FS}$
and $l_{\rm ph}\to L_{\rm s}$. One obtains
	\begin{equation}
		\eta = {1\over 5} \, c_{0} \, \rho_{\rm ph} \, L_{\rm s} \; ,
	\end{equation}
which vanishes as $T\to 0$ since $\rho_{\rm ph}\to 0$.

\subsection{Phonon viscosity in solids}

In a crystalline solid the phonon viscosity can be written as
		\begin{equation}
\eta = \alpha \, c_{\rm ph} \, u \, l_{\rm ph} \; ,
\label{eta_solid_new}
		\end{equation}
where $u$ is the phonon energy density and $\alpha$ is a numerical
factor of order unity depending on dimensionality and anisotropy
($\alpha=1/3$ in isotropic 3D bulk systems) \cite{ziman}.
In the ballistic regime, local hydrodynamic equilibrium is not established and a conventional bulk viscosity is therefore not strictly defined.
For this reason, $\eta$ should be intended as  an effective ballistic momentum-transfer
coefficient.

The relaxation time can be modeled as
			\begin{equation}
\tau_{\rm ph} = {1\over \displaystyle{1\over \tau_{\rm U}} +
{\displaystyle 1\over \tau_{\rm PD}} +
{\displaystyle 1\over \tau_{\rm B}} } \; ,
			\end{equation}
where $\tau_{\rm U}$ describes Umklapp processes, $\tau_{\rm PD}$ scattering on
point defects, and $\tau_B=L_{\rm s}/c_{\rm ph}$ boundary scattering.

In the low-temperature limit, $\tau_{\rm U}\to\infty$ and, for high-quality
samples, defect scattering can be neglected compared to boundary scattering.
Thus $\tau_{\rm ph}\to\tau_{\rm B}$ and $l_{\rm ph}\to L_{\rm s}$, giving
				\begin{equation}
					\eta = \alpha \, c_{0} \, u \, L_{\rm s} \; ,
				\end{equation}
which vanishes as $T\to 0$ since $u\to 0$.

For a carbon nanotube, which is effectively a quasi-one-dimensional system,
one has $u(T)\propto T^2$ for acoustic phonons with linear dispersion.
Therefore
					\begin{equation}
						\eta_{\rm NT} \propto T^2 \, L_{\rm s} \; .
					\end{equation}
Therefore, the effective phonon viscosity vanishes as $T\to 0$. This
result concerns momentum transport by thermally populated phonons and
does not, by itself, imply the absence of a force opposing the motion of
the He atom. Such a force, hereafter referred to as the phonon-mediated
drag force, results from momentum transfer between the moving He atom
and nanotube phonons through scattering processes. In particular, even
in the absence of thermally excited phonons, purely quantum spontaneous
phonon-emission processes may in principle produce a finite drag.

We stress that here we are considering only the phonon-mediated contribution
to dissipation. Additional mechanisms, such as direct scattering of the
particle on defects, may provide corrections depending on sample quality.

Also, the vanishing of an effective phonon viscosity does not, by itself, prove that the drag force
acting on the He atom vanishes. We accordingly consider the phonon-mediated momentum transfer,
which can be written schematically as

\begin{equation}
\mathbf{F}_{\mathrm{ph}} = \sum_{i,f} \left( n_i \Gamma_{i\to f} - n_f
\Gamma_{f\to i}\right) \left( \mathbf{P}_f-\mathbf{P}_i \right) \,.
\end{equation}

Here $n_i$ is the thermal population of state $i$, and $\Gamma_{i\to
f}$ is the transition rate from the state $i$ to the state $j$. The
momentum change of the flowing particle is $\mathbf{P}_f-\mathbf{P}_i$.
Summing the net forward and reverse transition rates over state pairs
gives the phonon-mediated force on the particle.

As T$\to$0, thermal phonon absorption is suppressed because the phonon population vanishes. Spontaneous phonon emission, however, is suppressed only
when the kinematic constraints discussed in Eq.~\eqref{system} forbid energy- and momentum-conserving transitions. This is the case for a particle in the
ground-state band below the critical velocity. The phonon-mediated drag vanishes
within the phonon-scattering mechanism considered here in this specific regime.

\section{Thermal conductivity and viscosity/entropy ratio}

The thermal conductivity reads
						\begin{equation}
\kappa = {1\over 3} \, c_{\rm ph} \, C \, l_{\rm ph} \; ,
						\end{equation}
and shares the same kinetic structure as $\eta$.
In the ballistic regime, $\kappa \propto T$ in 1D systems.

The viscosity-to-entropy ratio behaves as
	\begin{equation}
	{\eta \over s} \propto T \, L_{\rm s} \; ,
							\end{equation}
and vanishes as $T\to 0$.

\section{Conclusions}
This work examines a truly quantum theory for the flow of small particles in narrow nanotubes,
considering non-negligible periodic interface potentials $V_{\rm eff}$. 
Due to the inherent periodicity of $V_{\rm eff}$,
particles flowing through NTs can be described in terms of Bloch states and energy bands.
Flowing particles have wave-like character (due to relatively large De Broglie wavelength), and should not be
intended as point-like objects. 
When a flowing particle
is in the ground state band, scattering with the nanotube is quantum mechanically prohibited, due to the high
energy cost of phonon/plasmon excitations; full {\it superflow}, i.e. frictionless
mass transport is thus possible.
Restriction to the ground state band implies that fully {\it superflowing} particles cannot exceed a critical velocity
$v_{\rm c}$, which corresponds to the maximum slope of the ground state band.
The critical velocity is renormalized by the corrugation and periodicity of $V_{\rm eff}$, and by the particle mass.
In practice, $v_{\rm c}$ is reduced by large corrugations in $V_{\rm eff}$.
Below $v_{\rm c}$ full {\it superflow} remains possible, even in the presence of non-negligible energy
corrugations.
Above $v_{\rm c}$, instead, scattering is admitted due to occupation of excited states.
Nonetheless, partial {\it superflow} (i.e. quantum superposition of {\it superflowing} and
normal state) can persist well beyond $v_{\rm c}$, mitigating the overall friction force.

The inhibiting effect of $V_{\rm eff}$ on {\it superflow} provides a quantum mechanical generalization of the semi-classical picture,
which relates friction forces to interface potential corrugations. 
On the same footing, our results imply a possible qualitative rationalization of the permeability difference experimentally observed between CNTs and BN-NTs, where more corrugated water/nanotube interactions are expected.
The {\it superflow} mechanism is not necessarily specific to NTs, but
may extend to different nano-interfaces, and alternative topologies.
Applications in energy-efficient water filtration devices are currently being explored~\cite{filter}, to contrast increasing
shortage of clean water supplies. In the same breath, transformative impact in nanofluidics is expected, while
possible extension to 2D materials could open new perspectives in tribology phenomena.

We have also shown that finite-size effects lead to a vanishing phonon viscosity
as $T\to 0$ in both fluids and solids. 
In a carbon nanotube, the effective phonon viscosity scales as $\eta
\propto T^2 L_s$ and therefore vanishes as $T\to 0$. This vanishing
viscosity alone does not imply the absence of drag on the He atom.
Within the phonon-scattering mechanism considered here, the drag
vanishes when quantum spontaneous phonon emission is also kinematically
forbidden, as for a particle in the ground-state band below the critical
velocity.
These results highlight the crucial role of finite-size and dimensionality
in determining transport properties in nanoscale systems.
In any case, a quantitative comparison with experiments, dealing with many molecules at room temperature is beyond the scope of this work.

%\matmethods{
%\section*{Computational details}
%}

%\showmatmethods{} % Display the Materials and Methods section

%\acknow{
%%%%%%%%%%%%%%%%%%%%%%%%%%%%%%%%%%%%%%%%%%%%%%%%%%%%%%%%%%%%%%%%%%%%%%%%%%%%%%%%%%%%%%%%%%
\section{Acknowledgements}
A.A. thanks John F. Dobson for fruitful discussion, and acknowledges funding from the University
of Padova - PARD grant "Superflusso di acqua in quasi-assenza di attrito attraverso nanotubi di carbonio: ricerca del vero meccanismo quantistico". L.S. is partially supported by the European Quantum
Flagship Project "PASQuanS 2", by the European Union-NextGenerationEU within the National Center for HPC, Big Data and Quantum Computing
(Project No. CN00000013, CN1 Spoke 10: “Quantum Computing”), and by “Iniziativa Specifica Quantum” of INFN. A.A. and L.S. acknowledge the Italian Ministry of University and Research for the grant "Dipartimenti di Eccellenza - Frontiere Quantistiche", and are grateful to Prof. Francesco Ancilotto for fruitful discussion.
%%%%%%%%%%%%%%%%%%%%%%%%%%%%%%%%%%%%%%%%%%%%%%%%%%%%%%%%%%%%%%%%%%%%%%%%%%%%%%%%%%%%%%%%%%

%\showacknow{} % Display the acknowledgments section

\end{document}